\documentclass{article}
\ifdefined\pdfsuppressptexinfo \pdfsuppressptexinfo=-1 \fi
\newif\ifbodypart
\newif\ifappendixpart
\ifdefined\splitsetup
  \splitsetup
\else
  \bodyparttrue
  \appendixparttrue
\fi
\usepackage{microtype}
\usepackage{xcolor}
\usepackage{xurl}
\usepackage{algorithm}
\usepackage{algorithmic}
\usepackage{hyperref}

\usepackage[accepted]{mlsys2025}
\hypersetup{pdfsubject={Multi-LLM Serving}}
\newcommand{\papertitle}{RackRelay: Dynamic, High-Density Multi-LLM Serving on Rack-Scale GPUs}
\mlsystitlerunning{\papertitle}
\newcommand{\institution}[2]{\textsuperscript{\arabic{@affil#1}}#2}

\usepackage{graphicx}
\usepackage{placeins}
\usepackage{booktabs}
\usepackage{amsmath}
\usepackage{amssymb}
\usepackage{xspace}
\usepackage{multirow}
\usepackage{array}
\usepackage{tabularx}

\newif\ifcomments
\commentsfalse
\ifcomments
  \usepackage[textsize=tiny, color=red!8, bordercolor=red, linecolor=red]{todonotes}
\else
  \usepackage[disable]{todonotes}
\fi

\newcommand{\sysname}{\textsc{RackRelay}\xspace}
\newcommand{\mwmgr}{\texttt{rrmgr}\xspace}
\newcommand{\mcsim}{\texttt{rrsim}\xspace}
\newcommand{\mcengine}{\texttt{rrengine}\xspace}

\newcommand{\para}[1]{\smallskip\noindent\textbf{#1}\hspace{0.5em}}

\ifcomments
  \newcommand{\grumbler}[3]{\textcolor{#3}{\bf #1: #2}}
\else
  \makeatletter
  \newcommand{\grumbler}[3]{\@bsphack\@esphack}
  \makeatother
\fi

\begin{document}

\twocolumn[
\ifbodypart
\mlsystitle{\texorpdfstring{\parbox{0.65\textwidth}{\centering\papertitle}}{\papertitle}}
\else
\mlsystitle{Supplementary Material for ``\papertitle''}
\fi

\begin{mlsysauthorlist}
\mlsysauthor{Yiming Xiang}{ut}\quad
\mlsysauthor{Haiyang Shi}{bd}\quad
\mlsysauthor{Jiaxin Shan}{bd}\quad
\mlsysauthor{Emmett Witchel}{ut}\quad
\mlsysauthor{Liguang Xie}{bd}\par\smallskip
{\small
\institution{ut}{University of Texas at Austin}\qquad
\institution{bd}{ByteDance Inc.}}
\end{mlsysauthorlist}
\vskip 0.15in
\ifbodypart

\begin{abstract}
Inference providers serve large catalogs of LLMs on limited GPUs.
Model demand is highly skewed and changes over time, and the combined model footprint often exceeds GPU memory.
Providers must therefore share GPUs across models while meeting latency objectives.
Time sharing pays for expensive model reloads, and space sharing works only while the co-located models fit in GPU memory.
Emerging rack-scale systems have the memory capacity and bandwidth to combine both approaches, which we call \emph{time-space sharing}.
General serving engines like vLLM and SGLang cannot exploit this hardware for time-space sharing because they take tens of seconds to initialize and cannot migrate.
We present \sysname, a multi-LLM serving system that enables efficient time-space sharing on rack-scale GPUs.
\sysname migrates engines in milliseconds and preempts busy ones without losing work, manages model weights across five memory tiers, and dynamically schedules resources across the rack.
We also develop a trace-calibrated simulator to evaluate scheduling policies.
Experiments show that \sysname can serve 32 models on eight GPUs
with 96.16\% joint SLO attainment, compared with 87.77\% for
the best baseline Prism.

\end{abstract}

\fi
]

\ifbodypart
\section{Introduction}
\label{sec:intro}

Inference providers increasingly serve large numbers of LLMs, including
base models of different sizes, fine-tuned variants, and per-tenant
deployments that require isolation even when sharing the same model
weights. Our analysis of production serving traces (\S\ref{sec:bg-workload})
shows three workload characteristics. Traffic has a \emph{long tail}, in
which a small \emph{hot set} of models receives most requests and most
models are requested only occasionally. The \emph{workload changes} as
model popularity and request rates shift, growing or shrinking each
model's KV cache. Providers also run \emph{multiple serving engines per
model}, with different configurations or isolated workloads.

The long tail makes it impractical to keep every deployed model resident in HBM. The combined footprint of the deployed models can far exceed the aggregate HBM capacity of a GPU fleet, and under heavy demand even the hot set alone can exceed it.
Efficient serving therefore requires
dynamically sharing limited HBM capacity across models.
The goal is to maximize \emph{serving density}:
the number of models and model instances a fixed GPU fleet can
support while meeting their latency objectives. Higher serving
density improves \emph{cost efficiency}, letting providers
serve the same workload with fewer GPUs.

Existing systems improve serving density through \emph{time sharing}
and \emph{space sharing}. Time sharing swaps models between GPU
and host memory~\cite{serverlessllm}, but frequent
switching incurs expensive weight reloads, often limited by PCIe
bandwidth. Space sharing co-locates multiple models on one
GPU~\cite{muxserve,prism}, either through static hardware partitioning
such as MIG~\cite{mig} or through dynamic co-location, but only while their
combined weights and KV caches fit in HBM. In a production-trace run on our testbed,
SM utilization averages 63.9\%, HBM bandwidth averages 35.4\%, while HBM capacity use averages
70.8\%, making memory capacity a relatively tightest constraint. Neither time sharing nor space sharing
alone can efficiently handle workloads where the active model footprint exceeds HBM capacity and demand changes frequently.

Emerging rack-scale GPU systems create an opportunity to overcome
these limitations. The GPU rack\footnote{We
anonymize the specific accelerator model. Supplementary
Appendix~\ref{app:accel} reports its hardware specifications.} we use
combines large GPU HBM, high-bandwidth CPU--GPU memory access,
and rack-wide NVLink connectivity (\S\ref{sec:bg-gpu-rack}).
Each GPU provides 1.8\,TB/s of bidirectional NVLink
bandwidth. Each Grace CPU has 900\,GB/s of bidirectional
NVLink Chip-to-Chip (NVLink-C2C) bandwidth to its two GPUs~\cite{gracebwblog}.
These links make it cheap to offload, restore, and move weights and KV
caches. The rack's bandwidth and capacity motivate us to combine time sharing and space
sharing, which we call \emph{time-space sharing}.

However, these capabilities do not help by default. Time-space sharing
needs software that reallocates GPU resources as fast as model demand
changes, and existing LLM serving engines are not designed for it.
Initializing a vLLM engine takes 21.6--28.1\,s for 1.5B--32B Qwen models even with compilation
artifacts cached, while loading their weights from host memory over
NVLink-C2C takes less than 1\,s. This gap makes frequent engine creation impractical.
The rack's high bandwidth pays off only if engine state can also move fast.

Efficient time-space sharing therefore requires rapidly reallocating HBM among
existing engines as demand changes. When active engines no longer fit in HBM, the
system should \emph{preempt} some of them to reclaim HBM capacity.
When demand becomes imbalanced across GPUs, the system should
\emph{migrate} engines to rebalance load.
Making these operations fast presents three challenges. First,
preemption must keep unfinished requests across a sleep, and
migration must move those requests out of an engine whose
CUDA context is tied to its process and GPU. Second,
activating an engine on another GPU requires determining whether its
weights can be reused locally or must be
transferred. Third, GPU or tray-local scheduling cannot move load
from an overloaded tray to one with idle GPUs. Addressing these
challenges requires low-overhead engine preemption and migration,
reuse-aware weight management, and rack-wide scheduling.

We present \sysname, a multi-LLM serving system for time-space sharing
on rack-scale GPUs. \sysname keeps engines initialized and moves their
state. It co-designs model weight management, engine preemption and
migration, and rack-wide scheduling to reallocate GPU resources as
demand changes, and it achieves high serving density while meeting
latency objectives. This paper makes four contributions:

\begin{itemize}

\item \emph{Adaptive model weight management.}
We develop \mwmgr, which manages and shares model
weights across five memory tiers using topology-aware transfers
and shared weight mappings to minimize movement overhead and
memory duplication (\S\ref{sec:mwmgr}).

\item \emph{Fast engine preemption and migration.}
We develop \mcengine, which lets a busy engine give up HBM without
losing its work. A sleeping engine keeps its unfinished requests' KV in
LPDDR and wakes without repeating prefill. A migrating engine moves its
decoding requests into a warm standby engine of the same model on
another GPU, committing within tens of milliseconds while clients stay
connected (\S\ref{sec:migration}).

\item \emph{Preemptive scheduling and load balancing.}
We design a rack-level scheduler that preempts and migrates engines
across GPUs and compute trays to respond to changing demand and relieve
pressure on HBM capacity. It plans these operations over a receding
horizon to maximize SLO attainment (\S\ref{sec:sched}).

\item \emph{Simulation and hardware evaluation.}
We develop \mcsim, a trace-calibrated simulator for
evaluating scheduling policies. On eight GPUs, \sysname achieves 96.16\% SLO attainment with 32 models, compared to 87.77\% for the best baseline Prism(\S\ref{sec:eval}).

\end{itemize}

\section{Background and Motivation}
\label{sec:background}

\subsection{Multi-model serving workloads}
\label{sec:bg-workload}

\emph{Long-tail traffic.}
Figure~\ref{fig:trace}a quantifies request concentration in a public,
year-long trace from Chutes~\cite{chutestrace}.
Of 6.1 billion requests across 9{,}174 models, 80\% go to just 29 models
(0.32\%), while 5{,}321 models (58\%) receive fewer than one request
per hour on average and collectively account for only
0.13\%. We define the \emph{hot set} in each 10-minute window
as the smallest set of models accounting for at least 80\% of requests.
Under heavy load, the hot set's combined weights and KV caches can
still exceed HBM capacity, as in Figure~\ref{fig:cases}b.

\begin{figure}[!htbp]
\centering
\includegraphics[width=\columnwidth]{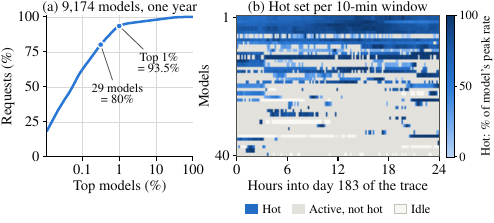}
\caption{Request concentration and hot-set churn in the Chutes
trace. (a) Cumulative request share of models ranked
by popularity. (b) The 40 models hot in at least one 10-minute window of
day 183; only seven are hot in every window. Darker blue marks a model
nearer its daily peak.
A model is active in a window if it receives at least one request.}
\label{fig:trace}
\end{figure}

\emph{Workload changes.}
The hot set and request rates shift within minutes.
On day 183, a 10-minute window contains a
median of 17 hot models, but 40 distinct models enter the hot set
over the day (Figure~\ref{fig:trace}b); the hot set changes
in 97\% of consecutive windows. Across Prism's four traces, the set of
models receiving requests in the preceding two minutes changes
54--766 times per hour. In 22\% of that day's 244
hot-set entries, the entering model's rate at least doubles from the
previous window. The seven always-hot models vary 1.6--2.3$\times$ over
the day. For the same request mix and latency, KV caches grow in
proportion to the request rate, so a placement can stop
fitting (Figure~\ref{fig:cases}c).

\emph{Multiple engines per model.}
Providers isolate tenants with
dedicated or per-tenant deployments~\cite{togetherdedicated,azuremultitenant} and
offer one model in latency- or throughput-oriented configurations that
differ in hardware, quantization, or parallelism~\cite{fireworksshapes,nimprofiles}.
Each dedicated deployment and each distinct configuration needs its own
engine, so one model can run as several engines (Figure~\ref{fig:cases}d).

\subsection{Time sharing and space sharing}
\label{sec:bg-sharing}

\emph{Time sharing} supports model catalogs larger than GPU HBM by
loading models when needed and evicting them when capacity runs short~\cite{vllmsleep}. Keeping infrequently used weights in host memory
avoids occupying HBM between requests (Figure~\ref{fig:cases}a).
However, each activation may require restoring weights, and a hot set
that exceeds HBM forces even frequently requested models to take turns
in it (Figure~\ref{fig:cases}b). High-bandwidth CPU–GPU interconnects can
reduce this overhead, making more frequent model switching practical.

\begin{figure}[t]
\centering
\includegraphics[width=\columnwidth]{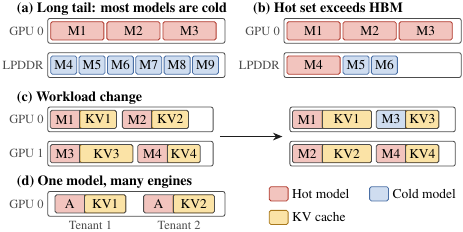}
\caption{HBM demand of multi-model serving workloads.
(a) Hot M1--M3 fill GPU~0, while cold M4--M9 reside in host memory (LPDDR).
(b) Hot M1--M3 occupy HBM, leaving
no room for hot M4. (c) As M1 and M2 grow hotter, their KV
caches no longer fit together on GPU~0, making their initial co-location
infeasible, while M3 turns cold and its KV cache shrinks. (d) Isolated
engines of one model maintain separate KV caches and may duplicate the same weights.}
\label{fig:cases}
\end{figure}

\emph{Space sharing} improves GPU utilization by co-locating multiple models on the same
GPU. Hardware partitioning such as MIG~\cite{mig} statically partitions GPU HBM,
which strands HBM capacity as demand shifts.
MPS~\cite{mps} shares SMs but does not manage HBM capacity. At the engine level, Prism's
kvcached~\cite{kvcached} allocates KV-cache memory on demand from a
pool shared across co-located engines.
Space sharing works only while the
co-located engines' weights and KV caches fit in HBM (Figure~\ref{fig:cases}c).

Time sharing handles HBM overflow, but used alone, it can leave much of the
HBM underutilized when serving small models.
Conversely, space sharing improves HBM utilization by co-locating multiple
models, but cannot accommodate an active footprint that exceeds HBM capacity.
Supporting both sharing modes can mitigate these complementary limitations.
Prism supports both modes through memory ballooning, idle-model
eviction, and request-level preemption~\cite{prism}. However, its
preemption operates on requests rather than engines, and its
migration takes effect only when the destination engine is ready.
Thus, supporting both sharing modes alone does not make engine-level reconfiguration
fast enough for dynamic scheduling.

\subsection{Rack-scale GPU systems}
\label{sec:bg-gpu-rack}

\begin{figure}[t]
\centering
\includegraphics[width=\columnwidth]{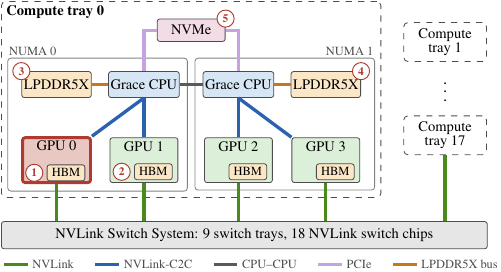}
\caption{Rack organization. From the perspective of GPU~0
(red), circled numbers identify five memory tiers: (1) local HBM,
(2) peer HBM, (3) local LPDDR, (4) remote LPDDR, and (5) NVMe.}
\label{fig:gpu-rack}
\end{figure}

Rack-scale GPU systems
combine large memory capacity with high-bandwidth interconnects.
Each rack includes 18 compute trays with a total of 36 Grace CPUs
and 72 GPUs (Figure~\ref{fig:gpu-rack}).
Each tray contains two superchips and
four 3.84\,TB NVMe SSDs for data storage.
Each superchip pairs one Grace CPU equipped with
480\,GB of LPDDR5X memory~\cite{gracedatasheet} with two GPUs via NVLink-C2C.
The bidirectional bandwidth between a Grace CPU’s LPDDR and one GPU is 450 GB/s, over 3.5 $\times$ PCIe~5.0 x16's bandwidth.
Nine NVLink switch trays interconnect all 72 GPUs into a
single rack-wide NVLink domain.

From a GPU's perspective, the rack exposes five memory tiers: local HBM,
peer HBM on other GPUs, local LPDDR attached to its Grace CPU, remote
LPDDR attached to other Grace CPUs, and NVMe SSDs
(Figure~\ref{fig:gpu-rack}). We use \emph{LPDDR} and \emph{host memory}
interchangeably.
These tiers offer different capacities, bandwidths, and transfer paths.

\subsection{Engines are slow to create and cannot move}
\label{sec:bg-engine}

Engines such as vLLM~\cite{vllm} create CUDA contexts, load compiled kernels, and capture
CUDA graphs during initialization.
On an idle GPU with compilation artifacts cached, initializing
vLLM engines for 20 Qwen-family models ranging from 1.5B to 32B
parameters takes 21.6--28.1\,s, while loading the weights from host memory takes less than
1\,s. Thus, engine initialization, rather than weight
movement alone, is a major obstacle to rapid model switching.

vLLM's sleep mode avoids most of the initialization overhead by preserving the engine
process and runtime. However, restoring weights is limited to a private CPU-memory copy
or storage, without leveraging potentially faster sources such as peer HBM or shared copies.
Moreover, sleep mode discards the KV cache, requiring a busy engine to either finish its
requests before sleeping or recompute their prefills after waking. The former delays memory
reclamation, while the latter repeats prefill and decoding work that grows with the output length.
Rack-scale GPU systems provide large LPDDR capacity and high-bandwidth NVLink-C2C connectivity,
enabling engines to offload unfinished requests' KV caches to host memory and sleep without
waiting for requests to finish. Upon waking, engines can restore the KV caches and resume
execution without recomputation.

Live migration presents a related challenge: an engine's CUDA context is tied to its
process and GPU, making direct migration difficult.
Process-checkpointing approaches such as CRIU
and cuda-checkpoint~\cite{criu,cudacheckpoint} require transferring
device state through host memory and do not directly support weights
shared across processes. Yet, continuing an engine's ongoing requests does
not necessarily require migrating its entire runtime. The essential execution state,
including its model weights, KV caches, and request state, can be
transferred independently of the engine runtime.

\section{\sysname Overview}
\label{sec:overview}

\sysname enables efficient time-space sharing on rack-scale GPU systems through
a co-designed software stack that dynamically reallocates GPU resources as model
demand changes. It manages and shares model weights across the rack's memory
hierarchy, enables fast engine preemption and migration without losing unfinished
work, and coordinates these operations through rack-wide scheduling. Together,
these capabilities allow \sysname to flexibly share HBM capacity across models
and rebalance workloads across GPUs within the same rack.

\sysname aims to maximize SLO attainment while serving a large catalog of LLMs
on a fixed GPU budget. Each model has a
time-to-first-token (TTFT) and a time-per-output-token (TPOT) SLO, and SLO
attainment is the percentage of requests that meet both.
Higher attainment lets a fixed GPU budget serve more
models at a target attainment, raising serving density.

As hot set shifts (\S\ref{sec:bg-workload}), the scheduler must frequently
adjust engine placement and HBM allocation across GPUs. Each transition
that stalls an engine's requests can cause SLO violations, limiting how
frequently the scheduler can rebalance load. Efficient time-space sharing
therefore requires engine reconfiguration on a sub-second timescale, rather
than the 21.6--28.1\,s required for engine creation. \sysname meets this
requirement through a co-designed software stack that fully exploits the
hardware capabilities of rack-scale GPU systems to enable rapid resource reallocation.

\begin{figure}[t]
\centering
\includegraphics[width=\columnwidth]{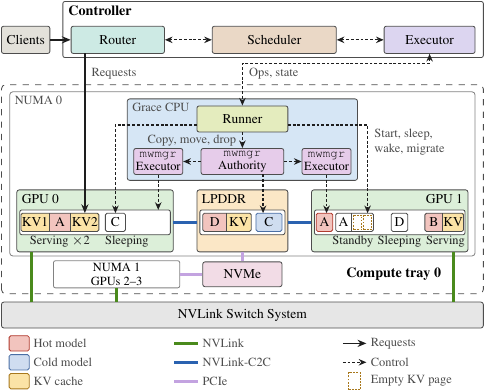}
\caption{\sysname architecture, showing one NUMA domain in detail.
Each runner manages the engines on its two GPUs, while the controller
coordinates placement and request routing. Two engines of model A
share one weight copy through \mwmgr. Sleeping model D
keeps its KV cache in LPDDR. Solid arrows show requests;
dashed arrows show control messages.}
\label{fig:ov-arch}
\end{figure}

Figure~\ref{fig:ov-arch} illustrates the architecture of \sysname.
A centralized controller coordinates request routing and resource
allocation across the rack. Within the controller, a router dispatches
client requests to engines, while a scheduler determines engine
placement and when engines should sleep, wake, or migrate (\S\ref{sec:sched}). An executor
translates these decisions into operations on the runners. On each
Grace CPU, a runner manages \mcengine instances (our modified vLLM) across its two GPUs
and coordinates their lifecycle operations with \mwmgr~(\S\ref{sec:mwmgr}), which manages
model weight copies across the rack's five-tier memory hierarchy.

Each \mcengine serves one model on one GPU. Rather than owning its weights,
an engine leases a weight placement from \mwmgr, allowing engines of the same
model to share physical weight copies. Engines obtain KV-cache memory from
kvcached's per-GPU HBM pool, which is shared among co-located engines on each GPU.
When an engine sleeps, it can offload unfinished requests' KV caches to LPDDR
and release its weight mappings and associated HBM capacity while retaining its
runtime. When an engine migrates, its execution state is transferred to a
pre-initialized \emph{standby} engine on another GPU, using rack-wide NVLink
connectivity to move KV caches efficiently. These mechanisms allow the scheduler
to reclaim HBM under memory pressure and redistribute workloads across GPUs without
expensive engine initialization or loss of unfinished work.

\begin{figure*}[t]
\centering
\includegraphics[width=\textwidth]{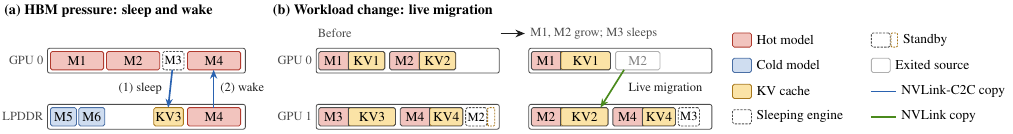}
\caption{(a) Time sharing for long-tail demand and hot-set overload
(Figure~\ref{fig:cases}a--b). (b) Live migration for changing placements
(Figure~\ref{fig:cases}c).}
\label{fig:ov-solutions}
\end{figure*}

Figure~\ref{fig:ov-solutions} illustrates how \sysname enables time-space
sharing under changing workloads. When the hot set exceeds HBM capacity
(Figure~\ref{fig:ov-solutions}a), the scheduler preempts busy engine M3,
offloading its unfinished requests' KV cache to LPDDR~(1), and wakes M4
into the freed HBM~(2). Meanwhile, cold long-tail models M5 and M6 remain
sleeping with their weights in LPDDR. When workload changes make the existing
placement infeasible (Figure~\ref{fig:ov-solutions}b), M2 live-migrates from
GPU~0 to a warm standby on GPU~1 while preserving client connections, and M3
sleeps to free capacity. These examples demonstrate how \sysname combines engine
preemption, live migration, and hierarchical memory management to dynamically
reallocate GPU resources as demand changes.

\section{\mwmgr: Weights Outside Engines}
\label{sec:mwmgr}

A \mcengine never owns its weights. It leases a
\emph{placement}, a copy of a model's weights in HBM, LPDDR, or NVMe,
from \mwmgr, which keeps copies across the five memory tiers of
\S\ref{sec:bg-gpu-rack}. Separating weights
from engines has three consequences. First, a migration
(\S\ref{sec:migration}) copies no weights from the source. Its
destination leases a copy that is usually still in its GPU's HBM,
because releasing a lease only lets the scheduler evict the copy. If
it was evicted, \mwmgr restores it from a copy in the destination's
NUMA domain. Second, a
sleeping engine keeps its weights' virtual addresses, so a wake reuses
its captured CUDA graphs. Third, because weights are typically
immutable during inference, engines of one model on one GPU can lease
one placement and share its physical copy; models whose weights can
change get one copy per engine.

\para{Leases.}
Instead of loading weights, an engine initializes its model structure
without them and maps a shareable handle to the HBM placement through
CUDA virtual memory management~\cite{cudavmm}, binding its parameters
before it captures CUDA graphs. It unmaps the weights on sleep and
remaps them at the same virtual addresses on wake, once \mwmgr has
restored any evicted placement from the fastest available copy.

\para{Placement operations.}
The scheduler decides where copies reside through two idempotent,
transactional operations, \emph{place} and \emph{drop}, and \mwmgr
picks the transfer path. An
\emph{authority} per NUMA domain tracks placements, and an
\emph{executor} per GPU manages device memory and performs transfers
(Figure~\ref{fig:ov-arch}). A copy becomes available only after its
transfer completes and is immutable once ready. \mwmgr never removes a
model's last copy and never moves or removes a leased HBM placement. A
failed transfer leaves the source unchanged, so a retry is safe.

\para{Topology-aware weight transfers.}
For each transfer, \mwmgr selects the fastest path from transfer costs
calibrated on our testbed, using NVLink between GPUs within and across
trays. Because a GPU reads the other Grace CPU's LPDDR in its tray at
only about 126\,GB/s and cannot directly access LPDDR in another tray,
\mwmgr stages weights from remote LPDDR through the HBM of a GPU near
the source, and the destination GPU retrieves them over NVLink. A ring
of small HBM chunks overlaps staging and transfer, so the model need not be
staged whole in HBM. Transfers
on disjoint links run concurrently, and weight restoration for waking
engines takes priority over background movement.

\section{Engine Migration and Preemption}
\label{sec:migration}

\sysname moves engine state with one mechanism and uses it in two ways.
Because an engine's runtime cannot leave its GPU
(\S\ref{sec:bg-engine}), live migration moves a serving engine's
execution state into a standby of the same
model on another GPU. It commits within tens of milliseconds
(\S\ref{sec:ev-mech}) without reconnecting clients, and decoding
requests keep their KV cache, so they repeat no prefill. Preemption is the same mechanism with the
engine's own GPU as the destination. A \emph{sleep} is the source
half, and a \emph{wake} is the destination half. We first describe the
state that moves, the critical path, and safety, and then how sleep
and wake reuse the protocol.

\subsection{Migration protocol}
\label{sec:mig-protocol}

Because the destination's
weights come from \mwmgr (\S\ref{sec:mwmgr}), \mcengine moves only
the state that continues each decoding request: its KV cache, token
history, KV block table, sampling state, and detokenizer state.
Requests not yet decoding move as prompts, and partially completed
prefills are recomputed, which mostly takes about as long as transferring
their state, or less.

\mcengine prepares the destination while the source freezes.
While the source stops admitting requests and finishes its current
step, the destination rebuilds request state from a snapshot of the
source's requests, prepares receive pages, and retakes its weight
lease. Once the source is frozen, the destination copies the KV pages
over NVLink through shared memory handles, in any order. This copy
takes milliseconds, so \mcengine needs no dirty tracking or iterative
pre-copy. A single commit then redirects new requests to the
destination. Client connections stay on the source, which relays the
destination's tokens after its own, so clients need not reconnect.

\para{Correctness and recovery.}
\label{sec:mig-correct}
Before a migration starts, \mcengine checks that both engines agree on
model and tokenizer configuration, KV-page geometry, and CUDA graph
settings. A
single commit point prevents both engines from serving the same
requests. Until the commit, the source retains all its state, so if a
step fails while the source is still available, the source continues
and the destination is reset. After the commit, the destination owns
the requests. The runner journals each migration, so after a
controller or runner failure it aborts or completes the unfinished
operation.
This commit rule also protects preemption.

\subsection{Engine preemption}
\label{sec:mig-preempt}

To sleep, an engine stops admitting requests and freezes, as a
migration source does, then offloads its unfinished requests' KV pages.
It unmaps its weights and releases its HBM but keeps its runtime,
request state, and client connections. The unfinished requests
therefore repeat no prefill after the wake (\S\ref{sec:bg-engine}).
A wake differs from a migration only in that the sleeping engine first
becomes a standby of its own model. The engine retakes its weight lease, and \mwmgr restores any
evicted weights at the same virtual addresses, so its CUDA graphs stay
valid. The unfinished requests and their KV then move into it through
the migration protocol, so a wake inherits migration's fast path.
An engine with no unfinished
requests sleeps without KV, and its wake restores only its weights.
Cold models in the long tail, such as M5 and M6 in
Figure~\ref{fig:ov-solutions}a, wait this way with their weights in
LPDDR.

\section{Time-Space Scheduler}
\label{sec:sched}

The scheduler decides which engines share each GPU and when to
sleep, wake, or migrate them. These decisions interact: waking an
engine may require freeing HBM, while excessive co-location can
cause SLO violations. We use a receding-horizon
planner~\cite{rawlings2017mpc} to maximize predicted SLO-satisfying
requests while accounting for transition delays and interference.
The controller estimates demand, decode times, and operation
latencies from recent observations. It executes only the
immediate operations and replans when an unserved model receives
a request, an operation completes, or every 0.5\,s.

\subsection{Planning Objective}
\label{sec:sched-objective}

For each candidate configuration $x$, the planner predicts the
number of requests meeting both TTFT and TPOT objectives over
a horizon of $H=16$\,s. Let $\mathrm{on}(x)$ denote models
that will serve after the planned transitions, and
$\mathrm{off}(x)$ the remaining models. The score $J(x)$ is modeled by
\begin{equation}
\label{eq:sched-j}
\sum_{m\in\mathrm{on}(x)} p_m
      \bigl(Q_m + \lambda_m H + R_m\bigr)
      + \sum_{m\in\mathrm{off}(x)} V_m .
\end{equation}
Here, $Q_m$ counts queued requests expected to meet TTFT after
activation, $\lambda_m H$ estimates new arrivals, and $R_m$
counts unfinished requests. The factor $p_m$ estimates TPOT
success under predicted decode latency using a lognormal model.
For inactive models, $V_m$ estimates requests that can still
meet their SLOs after a later wake; for idle models, we use
$V_m=\lambda_m H/2$. A configuration that exceeds any GPU's HBM
capacity receives $-\infty$.

The score accounts for activation delays, queued operations,
and preemptions needed to free memory. Sleeping a busy engine
also penalizes unfinished requests by increasing their average
TPOT.

To capture co-location interference, we predict model $m$'s
decode-step time on GPU $g$ as
\begin{equation}
\label{eq:sched-interference}
\hat{s}_m = s_m + \max\!\left(1,\frac{s_m}{q}\right)
\sum_{\substack{j\ne m\\j\text{ on }g}}
\rho_j\bigl(\min(q,s_j)+\sigma\bigr),
\end{equation}
where $s_m$ is the isolated decode-step time, $\rho_j$ is
engine $j$'s busy probability, and $q$ and $\sigma$ are
hardware-calibrated time-slice and switching costs. The
predicted slowdown lowers $p_m$, allowing the planner to
weigh co-location against preemption or migration.

\subsection{Plan Search and Execution}
\label{sec:sched-planning}

\para{Search.}
For each serving engine, the planner considers staying, sleeping,
or migrating to a compatible standby. An inactive model may
remain off or wake in an available slot. Ongoing transitions
cannot be changed. A bounded depth-first search assigns actions
to models and evaluates complete configurations using $J(x)$.
It prunes HBM-infeasible placements and heuristically
unpromising branches. The search visits at most 20{,}000 nodes
and accepts a new configuration only if its predicted gain
exceeds $\theta=0.25$. Algorithm~\ref{alg:replan} in
Appendix~\ref{app:sched} details the search
and pruning rules.

\para{Fairness guards.}
Maximizing SLO-satisfying requests can starve low-demand models.
A waiting-time guard eventually forces service for the most
overdue model, although it initially yields to busier models.
A second guard admits overdue requests when a GPU's serving
engines are all idle. An aging bonus further favors delayed
requests. Appendix~\ref{app:sched} gives the guard conditions.

\para{Execution.}
The controller executes operations in dependency order.
Before sleeping a busy engine, it reserves LPDDR for its KV
cache. Sleeps free HBM
before dependent wakes, and migrations wait for destination
weights. Activations are prioritized by expected benefit and
may be revised at the next replan.

\para{Standby preparation.}
A separate layout loop runs every 2\,s to prepare standbys
outside the scheduling critical path. It adds a standby on a
GPU where a model with demand has no slot, or uses spare HBM
for a standby of the busiest model served elsewhere, with at
most two such standbys per GPU. It retires cold standbys but preserves each
model's last slot.

\para{Weight management.}
The scheduler places and drops weight copies through \mwmgr. When a
plan needs HBM on a GPU, it reclaims ready copies as long as another copy remains. It will evict the copy with cheapest cost.
A copy's cost is its drop time plus
its restore time from the best remaining copy.
When the host memory is exhausted, the scheduler will offload the weight to lower tiers.

\section{Evaluation}
\label{sec:eval}

We evaluate \sysname on our rack-scale GPU testbed using controlled
workloads and production traces. Our evaluation answers six
questions:
\textbf{RQ1:} How well does \sysname adapt to changes
in model popularity and active catalog size?
(\S\ref{sec:ev-wlchange})
\textbf{RQ2:} How much does sharing model weights
across engines improve serving efficiency?
(\S\ref{sec:ev-sharing})
\textbf{RQ3:} How does \sysname perform on 
production traces?
(\S\ref{sec:ev-e2e})
\textbf{RQ4:} How frequently does the scheduler
reconfigure engines under production demand?
(\S\ref{sec:ev-actions})
\textbf{RQ5:} What are the costs of resuming preempted
engines and migrating active engines?
(\S\ref{sec:ev-mech})
\textbf{RQ6:} How accurately does \mcsim predict
hardware performance?
(\S\ref{sec:sched-emu-results})

\subsection{Experimental Setup}
\label{sec:ev-setup}

\para{Testbed.}
We use eight GPUs across two compute trays of a
rack (\S\ref{sec:bg-gpu-rack}). They provide 1,555\,GB of
usable HBM after runtime reservations. Each engine runs
on one GPU without tensor parallelism or MPS.
Smaller experiments use four GPUs in one compute tray and will be specified.

\para{Models and workloads.}
Our main catalog contains 64 distinct bf16 model
checkpoints. We use request traces from
Qwen~\cite{qwentrace,kvcachewild} and Chutes~\cite{chutestrace}.
All policies receive identical request arrivals,
input and output lengths, and model assignments
at each workload setting. Requests are replayed open-loop
to preserve offered demand, including during overload.

Table~\ref{tab:ev-workloads} summarizes the workloads:
controlled Chutes demand patterns, a weight-sharing
ablation, and Qwen-A and Chutes production replays.
Each run includes a warm-up before measurement, and
production replays use a 120\,s warm-up followed by
600\,s of measurement.

\begin{table}[t]
\centering
\caption{Evaluation workloads. Catalog size counts distinct
model checkpoints, and the sharing experiment uses two engines
per checkpoint. Durations exclude warm-up.}
\label{tab:ev-workloads}
\small
\begin{tabular}{@{}lccc@{}}
\toprule
Workload & GPUs & Models & Duration \\
\midrule
Hot-shift & 8 & 64 & 600\,s \\
Rotating & 4/8 & 16--64 & 400\,s \\
Weight sharing & 8 & 32 (64 engines) & 600\,s \\
Qwen-A & 8 & 64 & 600\,s \\
Chutes & 8 & 64 and 32 & 600\,s \\
\bottomrule
\end{tabular}
\end{table}

\para{SLOs and metrics.}
Following Prism~\cite{prism}, we define each model's
TTFT and TPOT objectives by scaling its isolated P95
latencies by factors $\alpha$ and $\beta$.
We measure these references at concurrency one using
200 requests after 20 warm-up requests. Unless stated
otherwise, we use $(\alpha,\beta)=(8,4)$.

We report SLO attainment. TTFT includes the delay from
the intended arrival until the first token. TPOT
is the average inter-token interval for each request,
including any stalls caused by engine transitions.
TTFT and TPOT attainment measure the fraction of
offered requests meeting each objective. Joint
attainment requires both objectives to be met.
All requests have equal weight, and failed or unfinished
requests remain in the denominator. The SLO-scale sweeps
report the two objectives separately, and the workload-change
experiments report joint attainment.

\para{Baselines.}
We compare \sysname with five scheduling policies.
All use the same serving engines, memory manager,
and KV-cache management where applicable.

\emph{Static} fixes model placement using reference
demand and does not serve unplaced models.
\emph{Reactive LRU} activates models on demand and
evicts least-recently-used residents, without migration.
Our \emph{Prism port}~\cite{prism} uses the paper's
placement and migration algorithms, based on request
rates and available KV memory.
Our \emph{ServerlessLLM port}~\cite{serverlessllm}
serves one model per GPU and selects destinations
based on estimated startup time.
\emph{MuxServe++} uses MuxServe-style
placement~\cite{muxserve}, computed from average
workload statistics, without dynamic reconfiguration.

The controlled workloads and 64-model production traces
compare Static, Reactive LRU, Prism, and \sysname.
The 32-model Chutes replay compares Prism, ServerlessLLM,
MuxServe++, and \sysname. We also evaluate a
\emph{NoShare} ablation that uses the same scheduler
as \sysname but disables model weight sharing
across engines.

\subsection{Adapting to Workload Changes}
\label{sec:ev-wlchange}

We first examine two patterns selected from Chutes:
rapid changes in the hot set and rotating demand
among models. Both require the scheduler to adjust
GPU allocations without repeatedly initializing
serving engines.

\begin{figure}[!t]
\centering
\includegraphics[width=\columnwidth]{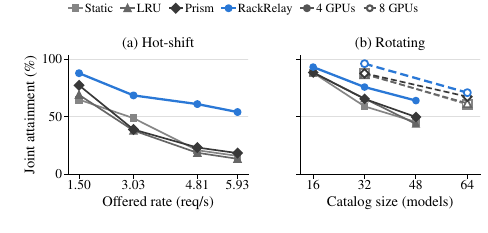}
\caption{Performance under changing workloads at
$(\alpha,\beta)=(8,4)$. (a) Hot-shift demand for 64 models
on eight GPUs at different offered request rates.
(b) Rotating demand with 16--48 models on four GPUs
(solid) and 32--64 models on eight GPUs (dashed).
All policies receive identical request streams at each setting.}
\label{fig:ev-wlchange}
\end{figure}

\para{Hot-set shifts.}
The hot-shift workload serves 64 models on eight GPUs.
It contains periods when previously cold models
become popular and receive bursts of requests.
We replay the workload at 1.50--5.93 requests/s
to examine increasing contention.

Figure~\ref{fig:ev-wlchange}(a) shows that
\sysname maintains higher joint SLO attainment
than the baselines across the tested rates.
At the lowest rate, it achieves 87.90\% attainment,
compared with 77.36\% for the strongest baseline, Prism.
At the highest rate, attainment is 54.16\% and
18.48\%, respectively. The largest gain over the strongest
baseline is 37.73 percentage points at 4.81 requests/s.

These results favor adapting placement as models become
hot. Unlike Static and Reactive LRU, both Prism and
\sysname can migrate engines, and \sysname jointly plans
sleeps, wakes, and migrations.

\para{Rotating demand.}
The rotating workload shifts requests among groups
of models while keeping the total request rate
nearly constant for each GPU budget. We vary the
active catalog from 16 to 48 models on four GPUs
and from 32 to 64 models on eight GPUs, at about
2.5 and 4.8 requests/s, respectively. This increases
the number of models competing for GPU memory without
proportionally increasing request volume.

Figure~\ref{fig:ev-wlchange}(b) shows that
\sysname achieves 93.21\% joint attainment with
16 models on four GPUs and 75.85\% with 32 models.
The strongest baseline achieves 88.48\% and
65.87\%, respectively. With 48 models, \sysname
attains 64.09\%, compared with 49.85\% for Prism.
On eight GPUs, it reaches 96.16\% with 32 models
and 70.98\% with 64, compared with Prism's
87.77\% and 67.48\%.

This result shows that \sysname adapts to both load and catalog changes within
a fixed GPU budget.

\subsection{Benefits of Model Weight Sharing}
\label{sec:ev-sharing}

Engines serving independent tenants or configurations
can share a checkpoint's weights while retaining separate
execution state and KV caches. We isolate the benefit
of this sharing.

We construct a workload with 32 distinct checkpoints
and two independent engines per checkpoint, giving
64 engines in total. We compare \sysname with
\emph{NoShare}, which runs the same time-space
scheduler but allocates separate model weights for
each engine. Both policies receive identical
engine-level request streams and use the same
eight GPUs. Thus, the comparison isolates the
benefit of weight sharing.

\begin{figure*}[!t]
\centering
\includegraphics[width=\textwidth]{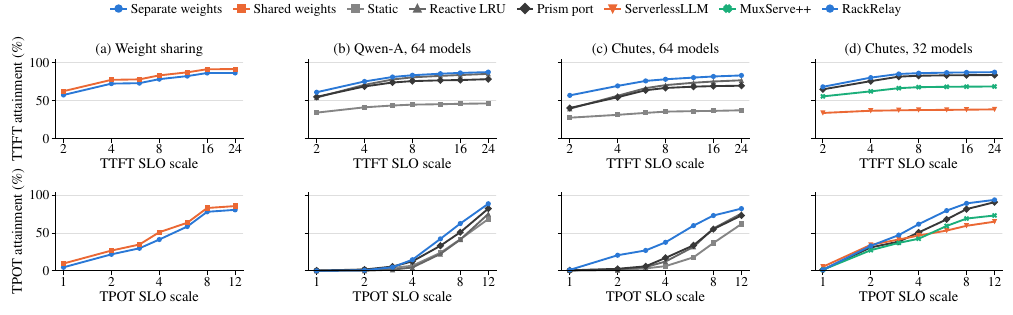}
\caption{SLO attainment on eight GPUs. (a) Weight sharing with
32 checkpoints and 64 engines, compared with separate weight
allocations under the same scheduler and request streams.
(b--d) Production replays of Qwen-A with 64 models and Chutes
with 64 and 32 models. Rows vary the TTFT and TPOT SLO scales
separately. Higher attainment is better.}
\label{fig:ev-sharing}
\label{fig:ev-production}
\end{figure*}

Figure~\ref{fig:ev-sharing}(a) compares SLO attainment
as the TTFT and TPOT objectives are relaxed.
At $\alpha=8$, sharing raises TTFT attainment from
78.49\% to 83.49\%. At $\beta=4$, it raises TPOT
attainment from 41.42\% to 51.09\%. Sharing improves
attainment across the plotted scales.

Avoiding duplicate weight allocations leaves more HBM
for KV caches and active engines, giving the scheduler
more feasible placements without merging execution state.

\subsection{Serving Production Traces}
\label{sec:ev-e2e}

We evaluate end-to-end performance using three
production-trace configurations from Qwen and Chutes:
Qwen-A with 64 models, and Chutes with 64 and 32 models.
Each runs on eight GPUs with the same model catalog
and resource budget across policies. Unlike the
controlled workloads, these traces combine changes
in request rate, model popularity, and request lengths.

Figure~\ref{fig:ev-production}(b--d) summarizes the results.
At the default TTFT scale, \sysname attains 83.70\%,
78.35\%, and 86.40\% on the three workloads.
The strongest baselines attain 80.90\%, 70.62\%,
and 82.99\%, respectively: Reactive LRU on the two
64-model workloads and Prism on Chutes with 32 models.

At the default TPOT scale, \sysname attains 14.74\%,
37.75\%, and 61.70\%, compared with 12.60\%,
17.20\%, and 50.79\% for Prism, the strongest baseline
on this metric. The largest TPOT gain at the default
scale is on Chutes with 64 models, where attainment
improves by 20.55 percentage points.

\sysname combines co-location with preemption and
migration. Static and MuxServe++ cannot revise placement,
Reactive LRU cannot migrate, and ServerlessLLM limits
concurrency to one model per GPU. Prism migrates less
frequently in these runs (\S\ref{sec:ev-actions}).

\subsection{Scheduler Actions Under Production Demand}
\label{sec:ev-actions}

We count completed sleeps, wakes, and live migrations
during each 600\,s production measurement window to
characterize how \sysname reconfigures engines.

\begin{figure}[!t]
\centering
\includegraphics[width=\columnwidth]{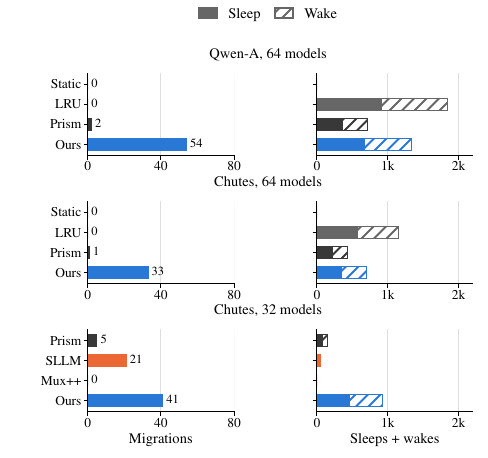}
\caption{Completed operations during each 600\,s production
measurement window. Rows show the three workloads. Left panels
show live migrations and right panels show sleeps (solid) and
wakes (hatched). SLLM and Mux++ denote ServerlessLLM and MuxServe++.}
\label{fig:ev-actions}
\end{figure}

As Figure~\ref{fig:ev-actions} shows, the scheduler
performs 54, 33, and 41 migrations on Qwen-A with
64 models and Chutes with 64 and 32 models, respectively.
The corresponding sleep counts are 672, 348, and 463,
while wake counts are 662, 348, and 464.
Prism completes 2, 1, and 5 migrations on these runs.
On the two 64-model traces, Reactive LRU performs
more sleeps and wakes but
no migrations. This experiment shows that \sysname's preemption and migration designs are used in the effective scheduler.

\subsection{Mechanism Overheads}
\label{sec:ev-mech}

We measure engine wakeup from different weight locations
and live migration, which underpin dynamic time-space sharing.

\begin{figure}[!t]
\centering
\includegraphics[width=\columnwidth]{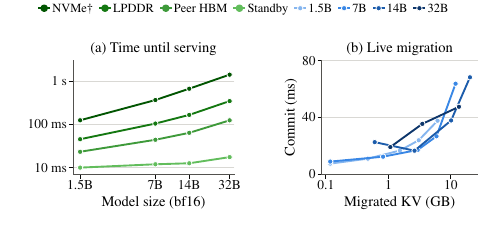}
\caption{Mechanism costs for 1.5B--32B models.
(a) Time until serving by weight source. $\dagger$
denotes an NVMe image in the page cache.
(b) Submission-to-commit migration latency within
one superchip, plotted against transferred KV bytes.}
\label{fig:ev-mech}
\end{figure}

\para{Resuming preempted engines.}
Engine preemption uses a sleep--wake cycle: sleep suspends
an engine and preserves unfinished requests' KV caches in
LPDDR; wake restores their state and resumes execution
without repeating prefill (\S\ref{sec:mig-preempt}).
Figure~\ref{fig:ev-mech}(a) measures the activation and
weight-restoration component of resumption.
Across 1.5B--32B models, standby activation takes
10.0--17.5\,ms. Waking an engine takes 23.3--124.0\,ms
when weights are available in peer HBM,
45.4--345.4\,ms from LPDDR, and 0.12--1.41\,s
from a page-cached NVMe image. The NVMe results
exclude cold storage reads. In contrast, initializing
a new serving engine takes 21.6--28.1\,s
(\S\ref{sec:bg-engine}).

\para{Live migration.}
Figure~\ref{fig:ev-mech}(b) shows migration latency
as the transferred KV state increases. The
same-superchip experiments cover 1--128 decoding
requests and 0.12--20.13\,GB of KV state.
Migrations commit in 7.5--68.2\,ms. The largest
transfer, 20.13\,GB for 64 requests of the 14B
model, takes 68.2\,ms. Additional measurements
across superchips with 16 decoding requests
commit in 10.5--36.1\,ms.

\subsection{Simulator Validation}
\label{sec:sched-emu-results}

We developed a trace-calibrated simulator \mcsim to compare scheduling policies before hardware
evaluation. We calibrate the simulator's parameters using measurements
collected on the target GPU hardware. On our rack, the mean absolute SLO-attainment error is
2.4\% on the training set and 5.6\% on 26 held-out runs.
We use the simulator to find better policies and assess their
performance on hardware.

\FloatBarrier

\section{Related Work}
\label{sec:related}

\para{Time sharing and fast cold starts.} Clockwork and AlpaServe
multiplex GPUs among DNN models~\cite{clockwork,alpaserve}, and
PipeSwitch keeps standby worker processes so that a model switch skips
process setup~\cite{pipeswitch}. For LLMs, ServerlessLLM uses
loading-optimized checkpoints and multi-tier
loading~\cite{serverlessllm}, BlitzScale and FaaScale fetch weights from
serving GPUs or by multicast and serve before loading
completes~\cite{blitzscale,faascale}, and Aegaeon scales models in and
out at token granularity, reusing engine components~\cite{aegaeon}.
\sysname instead keeps an initialized engine of every model, so a wake
restores at most its weights and its unfinished requests' KV.

\para{Space sharing.} MuxServe co-locates LLMs by popularity and
multiplexes their prefill and decode work~\cite{muxserve}.
Janus combines co-location and fast replica scaling using virtualized
HBM and peer-device weight transfers; deactivation drains in-flight
requests~\cite{janus}.
Prism~\cite{prism} combines time and space sharing
around kvcached's KV ballooning~\cite{kvcached}, evicts only idle models,
and preempts requests rather than engines (\S\ref{sec:bg-sharing}).
\sysname also maps KV with kvcached, but it sleeps busy engines with
their KV in LPDDR, places weights across five memory tiers, and migrates
engines into standbys as demand shifts
(\S\ref{sec:overview}--\S\ref{sec:sched}).
SANDHI merges components across fine-tuned models under an accuracy-loss
budget~\cite{sandhi}; \sysname shares unchanged weights between engines
of the same model.

\para{Moving serving state.} Llumnix migrates requests between a model's
instances by copying their KV in stages~\cite{llumnix}, and ServerlessLLM
migrates inference by recomputing KV at the destination~\cite{serverlessllm}.
SpotServe and D\'ej\`aVu also move KV state, on preemptible instances and
for fault tolerance~\cite{spotserve,dejavu}. \sysname moves all of an
engine's requests at once into a standby whose weights come from \mwmgr
and, unlike pre-copy VM
migration~\cite{clark2005live}, copies KV only after the freeze
while a relay keeps clients connected (\S\ref{sec:migration}).

\para{Request-level scheduling.} FastServe preempts requests at iteration
granularity~\cite{fastserve}, and QLM manages request queues against
SLOs~\cite{qlm}. These systems decide when and where requests
run, whereas \sysname's planner decides which engines serve on each GPU
and when they sleep, wake, or migrate (\S\ref{sec:sched}).

\section{Conclusion}
\label{sec:conclusion}

Sharing HBM capacity among many LLMs on rack-scale GPU systems requires
engines to sleep, wake, and move often as demand shifts, yet creating an
engine takes 21.6--28.1\,s. \sysname therefore keeps
initialized engines and moves their state. \mwmgr places weights across
five memory tiers, and the scheduler sleeps busy engines with their
unfinished requests' KV in LPDDR and migrates engines into
standbys on other GPUs. In isolation, same-superchip live migrations
commit in 7.5--68.2\,ms. With 32 models on eight GPUs, \sysname achieves 96.16\% SLO attainment against 87.77\% for the best baseline. At the highest tested hot-shift load, it also attains 54.16\%,
against 18.48\% for the strongest baseline.

\clearpage
\bibliographystyle{mlsys2025}
\bibliography{refs}

\ifdefined\paperextras\paperextras\fi
\fi

\ifappendixpart
\ifbodypart\clearpage\fi
\appendix

\section{Anonymized Accelerator Specifications}
\label{app:accel}

We anonymize the specific accelerator SKUs in this paper.
Table~\ref{tab:accel} lists the specifications of the example GPU rack
(\S\ref{sec:bg-gpu-rack}), one of its compute trays, one GPU, and one Grace
CPU. Rows marked with a dagger ($\dagger$) are our own measurements or
observations; all other rows are vendor specifications.

\begin{table*}[tp]
\centering
\caption{Hardware specifications of the example GPU rack, one compute
tray, one GPU, and one Grace CPU.}
\label{tab:accel}
\small
\begin{tabularx}{\textwidth}{@{}l>{\raggedright\arraybackslash}p{0.32\textwidth}>{\raggedright\arraybackslash}X@{}}
\toprule
Component & Specification & Value \\
\midrule
Rack & Compute trays & 18 (1RU each), each with 2 Grace CPUs and 4 GPUs \\
 & GPUs / Grace CPUs & 72 / 36, in one 72-GPU NVLink domain \\
 & NVLink switch trays & 9, each with 2 NVLink switch chips (18 chips in total) \\
 & Aggregate NVLink bandwidth & 130\,TB/s \\
\midrule
Compute tray & Superchips & 2, each pairing one Grace CPU with two GPUs over NVLink-C2C \\
 & NVMe data drives & 4 $\times$ 3.84\,TB E1.S \\
 & NVMe boot drive & 1 $\times$ 1.92\,TB M.2 \\
 & Network & 4 $\times$ ConnectX-7 single-port 400\,Gb/s NICs and 2 $\times$ BlueField-3 DPUs \\
\midrule
GPU & FP4 Tensor Core, dense / sparse & 10 / 20 PFLOPS \\
 & FP8 and FP6 Tensor Core, dense / sparse & 5 / 10 PFLOPS \\
 & INT8 Tensor Core, dense / sparse & 5 / 10 POPS \\
 & FP16 and BF16 Tensor Core, dense / sparse & 2.5 / 5 PFLOPS \\
 & TF32 Tensor Core, dense / sparse & 1.25 / 2.5 PFLOPS \\
 & FP32 & 80 TFLOPS \\
 & FP64 and FP64 Tensor Core & 40 TFLOPS \\
 & HBM & 186\,GB of HBM3E, 8\,TB/s \\
 & NVLink & Fifth generation, 18 links, 1.8\,TB/s bidirectional per GPU \\
 & Maximum power & Configurable up to 1,200\,W \\
 & Multi-Instance GPU (MIG) & Up to 7 instances \\
\midrule
Grace CPU & Cores & 72 Arm Neoverse V2~\cite{gracedatasheet} \\
 & L3 cache & 114\,MB~\cite{gracedatasheet} \\
 & Base frequency & 3.1\,GHz~\cite{gracedatasheet} \\
 & LPDDR5X & Up to 480\,GB~\cite{gracedatasheet} \\
 & NVLink-C2C to its two GPUs & 900\,GB/s bidirectional~\cite{gracebwblog} \\
\bottomrule
\end{tabularx}

\end{table*}

\section{Scheduler Details}
\label{app:sched}

This appendix describes the scheduler's objective estimation,
bounded plan search, fairness guards, and standby management.

\subsection{Objective Estimation}

\para{SLO prediction.}
The planner estimates the TPOT success probability $p_m$
using a lognormal model with log-width $1.5$. This captures
observed latency variation and errors in decode-time
estimation. For inactive models, $V_m$ estimates the number
of requests that can still satisfy their SLOs after a later
activation. For idle models, we use $V_m=\lambda_m H/2$
to approximate the benefit of waking on demand.

\para{Preemption penalty.}
Sleeping a busy engine delays its unfinished requests.
The planner estimates the sleep duration $\delta$ from the
longest activation delay on the engine's GPU and the
expected service time of newly activated models. If no
model is activated, it assumes a 15\,s sleep.

For a request with $r$ remaining output tokens, sleeping
increases its average TPOT by $\delta/r$. We account for
this delay by scaling its predicted TPOT success
probability by the ratio of success probabilities with
and without the added delay. This calculation uses a
lognormal model with log-width $0.35$, calibrated on
hardware runs. The penalty accumulates across repeated
preemptions, so a request is not credited twice for the
same sleep--wake cycle.

\subsection{Bounded Plan Search}

For each candidate model $m$, the planner constructs an
action set $O_m$. A serving engine may stay, sleep, or
migrate to a compatible standby on another GPU. An
inactive model may stay off or wake in an available
slot. Engines already in transition retain their
current actions until completion. Although sleeping
migration (\S\ref{sec:migration}) supports moving
unfinished requests, the default planner does not
select it.

The search evaluates complete assignments using
$J(x)$ (Eq.~\ref{eq:sched-j}). To prune partial
assignments, it computes an independent utility
$u_m(o)$ for each model and action. This utility
ignores co-location interference and operation
queues, and assumes a fixed 15\,s penalty for
sleeping a busy engine.

For a partial assignment $x$ covering models
$m_1,\ldots,m_{i-1}$, the pruning bound is
\begin{equation}
\label{eq:sched-bound}
U(x,i) =
\sum_{j<i}u_{m_j}(x_{m_j})
+\sum_{j\ge i}\max_{o\in O_{m_j}}u_{m_j}(o).
\end{equation}
Because the fixed sleep penalty can exceed the actual
delay, this is a heuristic bound rather than a
guaranteed upper bound.

Algorithm~\ref{alg:replan} shows the bounded
depth-first search performed at each replanning step.
The search discards assignments exceeding any GPU's
HBM capacity $C_g$ or failing the heuristic bound.
It explores at most 20{,}000 nodes and retains the
best complete configuration found.

To avoid unnecessary reconfiguration, the planner
keeps the current configuration $x^0$ unless the new
plan improves the predicted score by at least
$\theta=0.25$. The score accounts for transition
costs, with higher penalties for sleeping busy
engines than idle ones. The planner also discourages
sleeping an engine immediately after it wakes.
A current configuration that violates capacity or
fairness constraints is always rejected.

\begin{algorithm}[t]
\caption{Bounded search for a scheduler configuration.}
\label{alg:replan}
\small
\begin{algorithmic}[1]
\REQUIRE Models $M=(m_1,\ldots,m_n)$; guarded $O_m$;
         $J$, $U$, $C_g$, $\theta$; current configuration $x^0$
\ENSURE Accepted configuration $x^\ast$ or unchanged $x^0$
\STATE $S\gets\{(\emptyset,1)\}$;
       $J^\ast\gets-\infty$;
       $x^\ast\gets x^0$; $k\gets0$
\WHILE{$S\ne\emptyset$ and $k<20{,}000$}
    \STATE $(x,i)\gets\operatorname{pop}(S)$;
           $k\gets k+1$
    \IF{$\exists g:\operatorname{HBM}_g(x)>C_g$
        or $U(x,i)\le J^\ast$}
        \STATE \textbf{continue}
    \ENDIF
    \IF{$i=n+1$}
        \IF{$J(x)>J^\ast$}
            \STATE $(x^\ast,J^\ast)\gets(x,J(x))$
        \ENDIF
    \ELSE
        \FORALL{$o\in O_{m_i}$}
            \STATE $\operatorname{push}
            (S,(x\cup\{m_i\mapsto o\},i+1))$
        \ENDFOR
    \ENDIF
\ENDWHILE
\STATE $J^0\gets J(x^0)$
\IF{$x^0$ violates capacity or fairness guards}
    \STATE $J^0\gets-\infty$
\ENDIF
\IF{$J^\ast<J^0+\theta$}
    \STATE \textbf{return} $x^0$
\ENDIF
\STATE \textbf{return} $x^\ast$
\end{algorithmic}
\end{algorithm}

\subsection{Fairness Guards}

The planner uses two guards to prevent starvation.

\para{Waiting-time guard.}
Let $W_m$ be the age of model $m$'s oldest queued
or unfinished request. Define
\[
B_m=\max(30\,\mathrm{s},30T_m^{\mathrm{TTFT}}),
\]
where $T_m^{\mathrm{TTFT}}$ is its TTFT objective.
When the model with the largest normalized wait
$W_m/B_m$ reaches $W_m\ge B_m$, the planner removes
its \textsf{off} option to require service.

Before $W_m$ reaches $6B_m$, this requirement may
yield if serving the model would displace a busier
engine. The comparison uses active requests and
expected arrivals of the displaced model against
eligible queued requests and expected arrivals
of the waiting model. If the guard yields, the
planner restores the \textsf{off} option and
repeats the search. Once $W_m\ge6B_m$, the
requirement no longer yields.

\para{Idle-GPU guard.}
If a model's oldest request has missed its TTFT
objective and a GPU's serving engines are all
idle, the planner admits the waiting model.
This guard never yields and permits at most
one such activation per GPU. The objective
also includes an aging bonus for late requests.

\subsection{Execution and Standby Management}

\para{Memory reservation.}
Before sleeping a busy engine, the controller
reserves enough LPDDR for its KV cache. If
necessary, it evicts cached LPDDR weights with
the least expected loading benefit over NVMe.
It retains a local copy of the sleeping
engine's weights when capacity permits.
Sleeps release HBM before dependent wakes,
and migrations wait until destination weights
are available. Activations proceed in
decreasing order of estimated benefit.

\para{Standby placement.}
A separate layout loop runs every 2\,s to
prepare standbys outside the plan's critical
path. It adds a standby when a model has demand
but no slot on a GPU and the smoothed gain in
$J$ exceeds a configured threshold.
When spare HBM is available, it may also
prepare a standby for the busiest model
served elsewhere, allowing at most two such
additional standbys per GPU.

The loop retires standbys of cold models but
never removes a model's last slot. If waking
a sleeping model with unfinished requests
would require preempting a busy engine and
no suitable standby exists, the controller
prepares one on another GPU. It reserves
space for the runtime, model weights, and
saved KV cache so a later plan can wake or
migrate the model there.

\ifbodypart\else
\bibliographystyle{mlsys2025}
\bibliography{refs}

\begin{thebibliography}{35}
\providecommand{\natexlab}[1]{#1}
\providecommand{\url}[1]{\texttt{#1}}
\expandafter\ifx\csname urlstyle\endcsname\relax
  \providecommand{\doi}[1]{doi: #1}\else
  \providecommand{\doi}{doi: \begingroup \urlstyle{rm}\Url}\fi

\bibitem[{Alibaba}(2025)]{qwentrace}
{Alibaba}.
\newblock {Qwen-Bailian} anonymous dataset: Anonymized production {LLM} usage
  traces.
\newblock \url{https://github.com/alibaba-edu/qwen-bailian-usagetraces-anon},
  2025.
\newblock Apache-2.0 license. Accessed October 2026.

\bibitem[Bai et~al.(2020)Bai, Zhang, Zhu, and Jin]{pipeswitch}
Bai, Z., Zhang, Z., Zhu, Y., and Jin, X.
\newblock {PipeSwitch}: Fast pipelined context switching for deep learning
  applications.
\newblock In \emph{14th USENIX Symposium on Operating Systems Design and
  Implementation (OSDI 20)}, pp.\  499--514. USENIX Association, 2020.
\newblock ISBN 978-1-939133-19-9.
\newblock URL \url{https://www.usenix.org/conference/osdi20/presentation/bai}.

\bibitem[Clark et~al.(2005)Clark, Fraser, Hand, Hansen, Jul, Limpach, Pratt,
  and Warfield]{clark2005live}
Clark, C., Fraser, K., Hand, S., Hansen, J.~G., Jul, E., Limpach, C., Pratt,
  I., and Warfield, A.
\newblock Live migration of virtual machines.
\newblock In \emph{2nd Symposium on Networked Systems Design and Implementation
  (NSDI 05)}, pp.\  273--286, Boston, MA, 2005. USENIX Association.
\newblock URL
  \url{https://www.usenix.org/conference/nsdi-05/live-migration-virtual-machines}.

\bibitem[{CRIU Project}(2012)]{criu}
{CRIU Project}.
\newblock {CRIU}: Checkpoint/restore in userspace.
\newblock \url{https://criu.org/}, 2012.
\newblock Accessed October 2026.

\bibitem[Duan et~al.(2024)Duan, Lu, Duanmu, Li, Zhang, Lin, Stoica, and
  Zhang]{muxserve}
Duan, J., Lu, R., Duanmu, H., Li, X., Zhang, X., Lin, D., Stoica, I., and
  Zhang, H.
\newblock {MuxServe}: Flexible spatial-temporal multiplexing for multiple {LLM}
  serving.
\newblock In \emph{Proceedings of the 41st International Conference on Machine
  Learning (ICML)}, volume 235 of \emph{Proceedings of Machine Learning
  Research}, pp.\  11905--11917. PMLR, 2024.
\newblock URL \url{https://proceedings.mlr.press/v235/duan24a.html}.

\bibitem[{Embedded LLM}(2025)]{vllmsleep}
{Embedded LLM}.
\newblock Zero-reload model switching with {vLLM} sleep mode.
\newblock \url{https://vllm.ai/blog/2025-10-26-sleep-mode}, 2025.
\newblock {vLLM} Blog, October 2025. Accessed October 2026.

\bibitem[{Fireworks AI}(2025)]{fireworksshapes}
{Fireworks AI}.
\newblock Deployment shapes: One click deployment configured for you.
\newblock \url{https://fireworks.ai/blog/deployment-shapes}, 2025.
\newblock Fireworks AI Blog, October 2025. Accessed October 2026.

\bibitem[Fu et~al.(2024)Fu, Xue, Huang, Brabete, Ustiugov, Patel, and
  Mai]{serverlessllm}
Fu, Y., Xue, L., Huang, Y., Brabete, A.-O., Ustiugov, D., Patel, Y., and Mai,
  L.
\newblock {ServerlessLLM}: {Low-Latency} serverless inference for large
  language models.
\newblock In \emph{18th USENIX Symposium on Operating Systems Design and
  Implementation (OSDI 24)}, pp.\  135--153, Santa Clara, CA, 2024. USENIX
  Association.
\newblock ISBN 978-1-939133-40-3.
\newblock URL \url{https://www.usenix.org/conference/osdi24/presentation/fu}.

\bibitem[Gujarati et~al.(2020)Gujarati, Karimi, Alzayat, Hao, Kaufmann,
  Vigfusson, and Mace]{clockwork}
Gujarati, A., Karimi, R., Alzayat, S., Hao, W., Kaufmann, A., Vigfusson, Y.,
  and Mace, J.
\newblock Serving {DNNs} like {Clockwork}: Performance predictability from the
  bottom up.
\newblock In \emph{14th USENIX Symposium on Operating Systems Design and
  Implementation (OSDI 20)}, pp.\  443--462. USENIX Association, 2020.
\newblock ISBN 978-1-939133-19-9.
\newblock URL
  \url{https://www.usenix.org/conference/osdi20/presentation/gujarati}.

\bibitem[Gupta et~al.(2026)Gupta, Duran, Meda, An, Ananthanarayanan, and
  Iyer]{sandhi}
Gupta, V., Duran, O.~K., Meda, N.~S., An, I., Ananthanarayanan, G., and Iyer,
  A.
\newblock {SANDHI}: Fine-grained merging for memory efficient multi-model
  serving.
\newblock In \emph{Proceedings of the ACM SIGOPS 32nd Symposium on Operating
  Systems Principles (SOSP '26)}, pp.\  18--35, Prague, Czechia, 2026.
  Association for Computing Machinery.
\newblock \doi{10.1145/3830418.3843911}.

\bibitem[Gurfinkel(2024)]{cudacheckpoint}
Gurfinkel, S.
\newblock Checkpointing {CUDA} applications with {CRIU}.
\newblock
  \url{https://developer.nvidia.com/blog/checkpointing-cuda-applications-with-criu/},
  2024.
\newblock {NVIDIA} Technical Blog, July 2024. Tool:
  \url{https://github.com/NVIDIA/cuda-checkpoint}. Accessed October 2026.

\bibitem[Kwon et~al.(2023)Kwon, Li, Zhuang, Sheng, Zheng, Yu, Gonzalez, Zhang,
  and Stoica]{vllm}
Kwon, W., Li, Z., Zhuang, S., Sheng, Y., Zheng, L., Yu, C.~H., Gonzalez, J.~E.,
  Zhang, H., and Stoica, I.
\newblock Efficient memory management for large language model serving with
  {PagedAttention}.
\newblock In \emph{Proceedings of the 29th Symposium on Operating Systems
  Principles (SOSP '23)}, pp.\  611--626, Koblenz, Germany, 2023. Association
  for Computing Machinery.
\newblock \doi{10.1145/3600006.3613165}.

\bibitem[Li et~al.(2023)Li, Zheng, Zhong, Liu, Sheng, Jin, Huang, Chen, Zhang,
  Gonzalez, and Stoica]{alpaserve}
Li, Z., Zheng, L., Zhong, Y., Liu, V., Sheng, Y., Jin, X., Huang, Y., Chen, Z.,
  Zhang, H., Gonzalez, J.~E., and Stoica, I.
\newblock {AlpaServe}: Statistical multiplexing with model parallelism for deep
  learning serving.
\newblock In \emph{17th USENIX Symposium on Operating Systems Design and
  Implementation (OSDI 23)}, pp.\  663--679, Boston, MA, 2023. USENIX
  Association.
\newblock ISBN 978-1-939133-34-2.
\newblock URL
  \url{https://www.usenix.org/conference/osdi23/presentation/li-zhouhan}.

\bibitem[Menon \& Goldwasser(2025)Menon and Goldwasser]{gracebwblog}
Menon, P. and Goldwasser, I.
\newblock {NVIDIA} {Grace} {CPU} delivers high bandwidth and efficiency for
  modern data centers.
\newblock
  \url{https://developer.nvidia.com/blog/nvidia-grace-cpu-delivers-high-bandwidth-and-efficiency-for-modern-data-centers/},
  2025.
\newblock {NVIDIA} Technical Blog, December 2025. Accessed October 2026.

\bibitem[Miao et~al.(2024)Miao, Shi, Duan, Xi, Lin, Cui, and Jia]{spotserve}
Miao, X., Shi, C., Duan, J., Xi, X., Lin, D., Cui, B., and Jia, Z.
\newblock {SpotServe}: Serving generative large language models on preemptible
  instances.
\newblock In \emph{Proceedings of the 29th ACM International Conference on
  Architectural Support for Programming Languages and Operating Systems, Volume
  2 (ASPLOS '24)}, pp.\  1112--1127, La Jolla, CA, USA, 2024. Association for
  Computing Machinery.
\newblock \doi{10.1145/3620665.3640411}.

\bibitem[{Microsoft}(2026)]{azuremultitenant}
{Microsoft}.
\newblock Multitenancy and {Foundry} models.
\newblock
  \url{https://learn.microsoft.com/en-us/azure/architecture/guide/multitenant/service/foundry-models},
  2026.
\newblock Azure Architecture Center, updated October 2026. Accessed October
  2026.

\bibitem[Nixon et~al.(2026)Nixon, Durbin, Standhartinger, Gunawi, and
  Yang]{chutestrace}
Nixon, W., Durbin, J., Standhartinger, F., Gunawi, H.~S., and Yang, J.
\newblock A year in {LLM} serving: Workload evolution, caching and
  load-balancing.
\newblock \url{https://arxiv.org/abs/2608.13573}, 2026.
\newblock arXiv:2608.13573. Trace:
  \url{https://github.com/HarvardMadSys/chutes_workload}.

\bibitem[{NVIDIA}(2024)]{gracedatasheet}
{NVIDIA}.
\newblock {NVIDIA} {Grace} {CPU} superchip datasheet.
\newblock
  \url{https://resources.nvidia.com/en-us-grace-cpu/data-center-datasheet},
  2024.
\newblock Accessed October 2026.

\bibitem[{NVIDIA}(2025)]{nimprofiles}
{NVIDIA}.
\newblock Model profiles.
\newblock
  \url{https://docs.nvidia.com/nim/large-language-models/1.2.0/profiles.html},
  2025.
\newblock {NVIDIA} {NIM} for Large Language Models 1.2.0 documentation, updated
  January 2025. Accessed October 2026.

\bibitem[{NVIDIA}(2026{\natexlab{a}})]{mig}
{NVIDIA}.
\newblock {NVIDIA} multi-instance {GPU} user guide.
\newblock \url{https://docs.nvidia.com/datacenter/tesla/mig-user-guide/},
  2026{\natexlab{a}}.
\newblock Accessed October 2026.

\bibitem[{NVIDIA}(2026{\natexlab{b}})]{mps}
{NVIDIA}.
\newblock {NVIDIA} multi-process service ({MPS}).
\newblock \url{https://docs.nvidia.com/deploy/mps/index.html},
  2026{\natexlab{b}}.
\newblock Accessed October 2026.

\bibitem[{ovg-project}(2025)]{kvcached}
{ovg-project}.
\newblock {kvcached}: Virtualized elastic {KV} cache for dynamic {GPU} sharing
  and beyond.
\newblock \url{https://github.com/ovg-project/kvcached}, 2025.
\newblock Apache-2.0 license. Accessed October 2026.

\bibitem[Patke et~al.(2024)Patke, Reddy, Jha, Qiu, Pinto, Narayanaswami,
  Kalbarczyk, and Iyer]{qlm}
Patke, A., Reddy, D., Jha, S., Qiu, H., Pinto, C., Narayanaswami, C.,
  Kalbarczyk, Z., and Iyer, R.
\newblock Queue management for {SLO}-oriented large language model serving.
\newblock In \emph{Proceedings of the 2024 ACM Symposium on Cloud Computing
  (SoCC '24)}, pp.\  18--35, Redmond, WA, USA, 2024. Association for Computing
  Machinery.
\newblock \doi{10.1145/3698038.3698523}.

\bibitem[Perry \& Sakharnykh(2020)Perry and Sakharnykh]{cudavmm}
Perry, C. and Sakharnykh, N.
\newblock Introducing low-level {GPU} virtual memory management.
\newblock
  \url{https://developer.nvidia.com/blog/introducing-low-level-gpu-virtual-memory-management/},
  2020.
\newblock {NVIDIA} Technical Blog, April 2020.

\bibitem[Rawlings et~al.(2017)Rawlings, Mayne, and Diehl]{rawlings2017mpc}
Rawlings, J.~B., Mayne, D.~Q., and Diehl, M.~M.
\newblock \emph{Model Predictive Control: Theory, Computation, and Design}.
\newblock Nob Hill Publishing, 2nd edition, 2017.
\newblock ISBN 978-0975937730.
\newblock URL \url{https://sites.engineering.ucsb.edu/~jbraw/mpc/}.

\bibitem[Strati et~al.(2024)Strati, McAllister, Phanishayee, Tarnawski, and
  Klimovic]{dejavu}
Strati, F., McAllister, S., Phanishayee, A., Tarnawski, J., and Klimovic, A.
\newblock D{\'e}j{\`a}{V}u: {KV}-cache streaming for fast, fault-tolerant
  generative {LLM} serving.
\newblock In \emph{Proceedings of the 41st International Conference on Machine
  Learning (ICML)}, volume 235 of \emph{Proceedings of Machine Learning
  Research}, pp.\  46745--46771. PMLR, 2024.
\newblock URL \url{https://proceedings.mlr.press/v235/strati24a.html}.

\bibitem[Sun et~al.(2024)Sun, Huang, Zhao, Xiao, Zhang, Li, and Lin]{llumnix}
Sun, B., Huang, Z., Zhao, H., Xiao, W., Zhang, X., Li, Y., and Lin, W.
\newblock {Llumnix}: Dynamic scheduling for large language model serving.
\newblock In \emph{18th USENIX Symposium on Operating Systems Design and
  Implementation (OSDI 24)}, pp.\  173--191, Santa Clara, CA, 2024. USENIX
  Association.
\newblock ISBN 978-1-939133-40-3.
\newblock URL
  \url{https://www.usenix.org/conference/osdi24/presentation/sun-biao}.

\bibitem[{Together AI}(2025)]{togetherdedicated}
{Together AI}.
\newblock On-demand dedicated endpoints: Run inference with unmatched
  price-performance \& control at scale.
\newblock \url{https://www.together.ai/blog/on-demand-dedicated-endpoints},
  2025.
\newblock Together AI Blog, March 2025. Accessed October 2026.

\bibitem[Wang et~al.(2025)Wang, Han, Wei, Shen, Zhang, Fang, Chen, Yu, and
  Chen]{kvcachewild}
Wang, J., Han, J., Wei, X., Shen, S., Zhang, D., Fang, C., Chen, R., Yu, W.,
  and Chen, H.
\newblock {KVCache} cache in the wild: Characterizing and optimizing {KVCache}
  cache at a large cloud provider.
\newblock In \emph{2025 USENIX Annual Technical Conference (USENIX ATC 25)},
  pp.\  465--482, Boston, MA, 2025. USENIX Association.
\newblock ISBN 978-1-939133-48-9.
\newblock URL
  \url{https://www.usenix.org/conference/atc25/presentation/wang-jiahao}.

\bibitem[Wu et~al.(2026)Wu, Zhong, Zhang, Liu, Liu, Sun, Huang, Liu, and
  Jin]{fastserve}
Wu, B., Zhong, Y., Zhang, Z., Liu, S., Liu, F., Sun, Y., Huang, G., Liu, X.,
  and Jin, X.
\newblock {FastServe}: {Iteration-Level} preemptive scheduling for large
  language model inference.
\newblock In \emph{23rd USENIX Symposium on Networked Systems Design and
  Implementation (NSDI 26)}, pp.\  57--74, Renton, WA, 2026. USENIX
  Association.
\newblock ISBN 978-1-939133-54-0.
\newblock URL
  \url{https://www.usenix.org/conference/nsdi26/presentation/wu-bingyang}.

\bibitem[Xiang et~al.(2025)Xiang, Li, Qian, Yang, Zhu, Yu, Zhai, Liu, Jin, and
  Zhou]{aegaeon}
Xiang, Y., Li, X., Qian, K., Yang, Y., Zhu, D., Yu, W., Zhai, E., Liu, X., Jin,
  X., and Zhou, J.
\newblock {Aegaeon}: Effective {GPU} pooling for concurrent {LLM} serving on
  the market.
\newblock In \emph{Proceedings of the ACM SIGOPS 31st Symposium on Operating
  Systems Principles (SOSP '25)}, pp.\  1030--1045, Seoul, Republic of Korea,
  2025. Association for Computing Machinery.
\newblock \doi{10.1145/3731569.3764815}.

\bibitem[Yu et~al.(2026{\natexlab{a}})Yu, Yang, Jia, Su, Yao, Lan, Yang, Wang,
  Cheng, Wang, Wang, and Chen]{faascale}
Yu, M., Yang, R., Jia, C., Su, Z., Yao, S., Lan, T., Yang, Y., Wang, Z., Cheng,
  Y., Wang, W., Wang, A., and Chen, R.
\newblock {FaaScale}: Unlocking fast {LLM} scaling for serverless inference.
\newblock In \emph{Proceedings of Machine Learning and Systems 8 (MLSys 2026)},
  2026{\natexlab{a}}.
\newblock URL
  \url{https://proceedings.mlsys.org/paper_files/paper/2026/hash/6e32c247076c2c0fb381e022c02d2c78-Abstract-Conference.html}.

\bibitem[Yu et~al.(2026{\natexlab{b}})Yu, Qiao, Ma, Li, Yang, Tong, Wang, Xie,
  An, Cao, Bao, Vij, Ding, Wang, Lu, Wang, Gao, Xu, Shu, Xing, and
  Sheng]{prism}
Yu, S., Qiao, Y., Ma, M., Li, Y., Yang, S., Tong, X., Wang, Y., Xie, Z., An,
  Y., Cao, S., Bao, K., Vij, D., Ding, X., Wang, Y., Lu, Q., Wang, Z., Gao, G.,
  Xu, H., Shu, J., Xing, J., and Sheng, Y.
\newblock {Prism}: {Cost-Efficient} {Multi-LLM} serving via {GPU} memory
  ballooning.
\newblock In \emph{20th USENIX Symposium on Operating Systems Design and
  Implementation (OSDI 26)}, pp.\  75--93, Seattle, WA, July
  2026{\natexlab{b}}. USENIX Association.
\newblock ISBN 978-1-939133-55-7.
\newblock URL
  \url{https://www.usenix.org/conference/osdi26/presentation/yu-shan}.

\bibitem[Zhang et~al.(2025)Zhang, Wang, Liu, Wei, Shan, Chen, and
  Chen]{blitzscale}
Zhang, D., Wang, H., Liu, Y., Wei, X., Shan, Y., Chen, R., and Chen, H.
\newblock {BlitzScale}: Fast and live large model autoscaling with {$O(1)$}
  host caching.
\newblock In \emph{19th USENIX Symposium on Operating Systems Design and
  Implementation (OSDI 25)}, pp.\  275--293, Boston, MA, 2025. USENIX
  Association.
\newblock ISBN 978-1-939133-47-2.
\newblock URL
  \url{https://www.usenix.org/conference/osdi25/presentation/zhang-dingyan}.

\bibitem[Zhou et~al.(2026)Zhou, Wang, Zhou, Liu, Wang, Peng, Wang, Zhang, Yin,
  Tian, Fu, Liu, Peng, Yang, Cui, Miao, and Zhang]{janus}
Zhou, T., Wang, Y., Zhou, Y., Liu, Z., Wang, Z., Peng, Y., Wang, Y., Zhang, Y.,
  Yin, J., Tian, K., Fu, F., Liu, T., Peng, T., Yang, T., Cui, B., Miao, X.,
  and Zhang, K.
\newblock {Janus}: {Multi-LLM} serving at production scale.
\newblock In \emph{Proceedings of the ACM SIGOPS 32nd Symposium on Operating
  Systems Principles (SOSP '26)}, pp.\  1--17, Prague, Czechia, 2026.
  Association for Computing Machinery.
\newblock \doi{10.1145/3830418.3843867}.

\end{thebibliography}
\fi
\fi

\end{document}